\documentclass{article}
\usepackage{multicol}
\usepackage{graphicx} % Required for inserting images
\usepackage{subcaption} % Required for subimages
\usepackage{amsmath} % Math
\usepackage{textgreek} % Greek
\usepackage{xcolor}
\usepackage{bm}
\usepackage{geometry} % Adjust margins
\usepackage{float}
\usepackage{placeins}
\usepackage{comment}
\usepackage{setspace} % Adjust text spacing
\usepackage{enumitem} % Make lists
\usepackage{authblk} % Author affiliations
\usepackage[bottom, symbol]{footmisc} % Choose footnote icon and put in bottom
\DefineFNsymbols{sym}{\textdagger \textdaggerdbl \textparagraph %
{\textdagger\textdagger} {\textdaggerdbl\textdaggerdbl} %
{\textparagraph\textparagraph}}
\setfnsymbol{sym}
\usepackage[
backend=biber,
style=chem-acs,
sorting=none,
safeinputenc
]{biblatex}
\usepackage{titlesec}
\titlespacing*{\section} {0pt}{2ex}{0ex}
\titlespacing*{\subsection} {0pt}{2ex}{0ex}

\titlespacing*{\subsubsection} {0pt}{2ex}{0ex}
\begin{document}

\renewcommand\Affilfont{\itshape\small}

\title{\textbf{Resolving ferroelectric domains in epitaxial hafnia}}

\author[1]{Johanna van Gent González$^{*}$}
\author[1,2]{Martin F. Sarott$^{*}$}
\author[3]{Gabriele Selvaggio}
\author[3]{Roger Proksch\footnote{Roger.Proksch@oxinst.com}}
\author[1,2]{Beatriz Noheda\footnote{b.noheda@rug.nl}}

\affil[1]{Zernike Institute for Advanced Materials, University of Groningen, Groningen, The Netherlands}
\affil[2]{Groningen Cognitive Systems and Materials Center (CogniGron), University of Groningen, Groningen, The Netherlands}
\affil[3]{Asylum Research, Oxford Instruments, Santa Barbara, CA, USA}
\affil[*]{These authors contributed equally to this work.}

\date{}
\maketitle

\renewcommand\thesection{\gulliver{\arabic{section}}}
\captionsetup[figure]{labelfont={bf},labelformat={default},labelsep=period,name={Fig.}}
\captionsetup[table]{labelfont={bf},labelformat={default},labelsep=period,name={Table}}

\vspace*{-3mm}
\noindent \textbf{Fifteen years after the original discovery of ferroelectricity in polycrystalline hafnia films by Böscke \emph{et al.}, hafnia has established itself as a leading ferroelectric material owing to its CMOS compatibility and persistent ferroelectric character at the nanoscale. However, resolving the intrinsic ferroelectric domain microstructure in hafnia films by piezoresponse force microscopy (PFM), has remained elusive, which is in large part due to the small effective piezoelectric coefficient ($d_{eff}$) of the material and the ultra-low thicknesses at which these films are often stabilized. In this work we resolve the pristine ferroelectric domain configuration in epitaxial HfO$_2$ thin films through the use of the highly sensitive interferometric dual-AC resonance tracking (iDART) approach to PFM. Direct imaging of the nanoscale domains in orthorhombic (\(Pca2_1\)) hafnia provides additional insight into the formation of this ferroelectric phase and potential contributing factors to the commonly reported wake-up and fatigue effects upon electrical cycling. Subsequent comparison of [111]-oriented orthorhombic and rhombohedral (\(R3m\)) hafnia verifies the structural and functional differences of these two ferroelectric phases.}

\begin{multicols}{2}
Piezoresponse force microscopy (PFM) is a form of scanning probe microscopy that maps the electromechanical response of materials at the nanoscale. Within the field of ferroelectrics, PFM has become an indispensable tool for studying ferroelectric properties and has enabled the discovery of new phenomena occurring at the nanoscale, birthing the field of "nanoferroics" in the process \cite{Kalinin2002ImagingSurfaces,Gruverman2006NanoscaleTrends}. Mapping of ferroelectric domains in epitaxial thin films makes use of the converse piezoelectric effect, whereby the application of an AC bias to a scanning probe tip results in an oscillating deformation of the film that can be detected. This has been demonstrated across a wide range of staple ferroelectric materials (e.g. Pb(Zr$_{1-x}$Ti$_x$)O$_3$ \cite{Gruverman1996ScanningFilms}, BaTiO$_3$ \cite{Kalinin2002ImagingSurfaces}, BiFeO$_3$ \cite{Chu2007DomainVicinality}) to obtain valuable information concerning the energetic balance of the many factors governing domain formation (phase stability, depolarization fields, domain wall energy, etc.) for materials under epitaxial (and/or chemical) strain. \cite{Kalinin2006VectorMicroscopy, Kalinin2007ScanningNanoscale, Soergel2011PiezoresponsePFM, Gruverman2019PiezoresponsePhenomena}

\begin{figure*}[!ht]
    \centering
    \includegraphics[width=\linewidth]{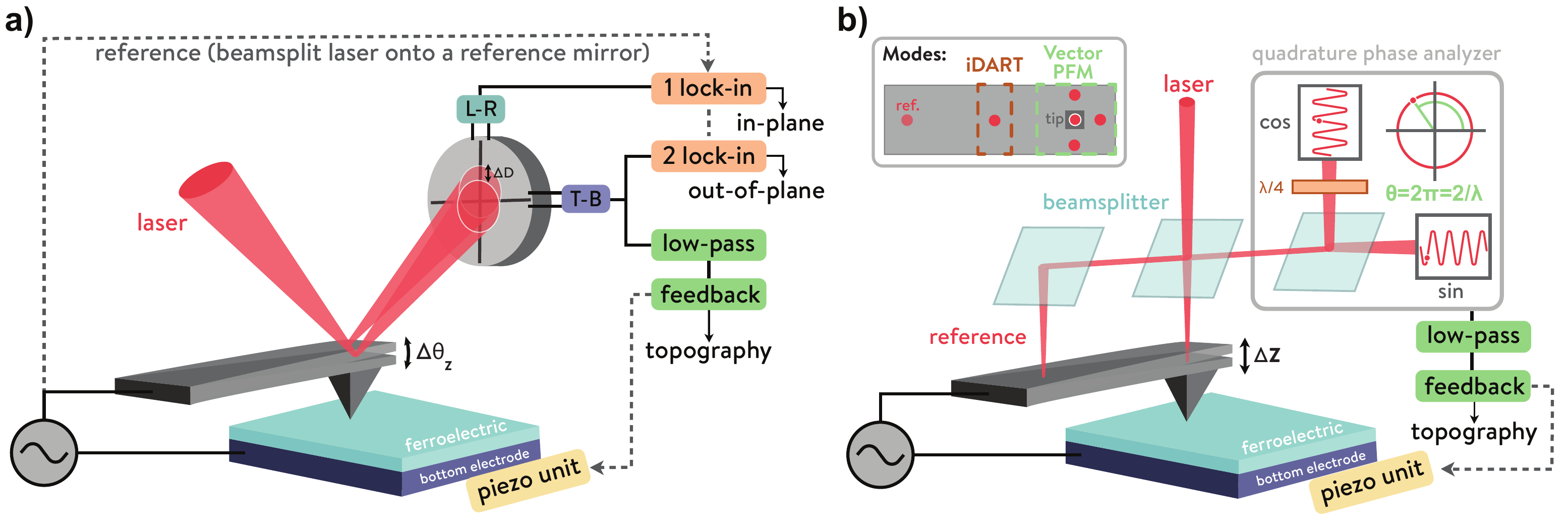}
\caption{Schematic diagrams highlighting the detection mechanism for a) typical PFM based on optical beam deflection (OBD) and b) interferometry-based PFM using a quadrature phase differential interferometer (QPDI). As shown in the top left corner of b), the sensitivity of the cantilever to different distortion directions can be tuned during single-frequency (iSF) vector PFM by positioning the laser beam at different off-centre positions relative to the tip. During iDART measurements, the laser beam is positioned halfway down the cantilever to further increase signal amplification.}
    \label{fig:INTRO}
\end{figure*}

Since its discovery in 2011 \cite{Boscke2011FerroelectricityFilms}, ferroelectric hafnia has become a figurehead material within the ferroelectric community due to its unique combination of CMOS compatibility and nanoscale ferroelectricity, attracting interest from industry and academia alike \cite{Silva2023RoadmapDevices,Schroeder2025FerroelectricityDevices}. Given its popularity, it can strike one as surprising that PFM imaging of domain configurations in epitaxial films of hafnia is scarce and, unlike what is observed in other epitaxial ferroelectrics, has, thus far, not revealed a clearly ordered domain microstructure or domain wall orientation \cite{Tan2023VectorFilms,Bemis2026IDART:Mapping}. The main reason behind the scarcity of such measurements is that the effective piezoelectric coefficient $d_{eff}$ of ferroelectric hafnia (whether positive or negative \cite{Dutta2021PiezoelectricityHafnia, Buragohain2022QuantificationMicroscopy, Cheng2024TunableStrain, Lu2024ElectricallyHf0.5Zr0.5O2}) is rather small when compared to most common ferroelectrics, averaging a $d_{33, eff}$ of 3 pm/V (for instance Pb(Zr$_{0.52}$Ti$_{0.48}$)O$_3$ films show a $d_{33,eff}$ of 125 pm/V \cite{Nguyen2014EffectSubstrates}). This imposes a need for high signal-to-noise ratios which, for a film of a given thickness, may be achieved by decreasing the noise floor and/or increasing the AC amplitude to obtain a larger deformation. Taking the latter approach is not advisable, as increasing the applied voltage will increase electrochemical and electrostatic contributions to PFM imaging \cite{Vasudevan2017FerroelectricNanoscale}. This is particularly so for a material such as hafnia which, as consequence of its ionic (oxygen/oxygen vacancies) diffusion coefficients, is notorious for artifacts and a large variability across PFM measurements performed under different conditions. As a result, intrinsic and extrinsic contributions to PFM measurements of this material are exceedingly difficult to decouple. \cite{Martin2014FerroelectricityFerroelectric,Lee2018FerroelectricitySubstrate, Tan2023VectorFilms}

The standard method for PFM measurements relies on the application of a single frequency and near-resonance bias to the cantilever, followed by subsequent optical beam deflection (OBD) to measure the resulting amplitude and phase (Fig. \ref{fig:INTRO}a) \cite{Meyer1988NovelMicroscopy, Guthner1992LocalMicroscopy}. The sensitivity of such measurements was later found to be improved when using "dual-AC resonance tracking" (DART), which uses two AC excitations to track the resonant frequency, allowing the cantilever to be operated at or near resonance \cite{Rodriguez2007Dual-frequencyMicroscopy}. Nonetheless, this approach is limited by the need to apply an AC bias large enough to obtain a usable signal-to-noise ratio, which can introduce a plethora of artifacts to measurements that will be further amplified by such on-resonance measurements.

Interferometric PFM is based on the optical path difference between the laser beam reflecting from the cantilever tip and the laser beam reflecting from a reference point on the static base of the cantilever (see Fig. \ref{fig:INTRO}b). Detection of the material's response to an applied field is then measured by a quadrature phase differential interferometer (QPDI), which has a 30 times lower noise level than OBD detection \cite{Paolino2013QuadratureSpectroscopy, Bemis2026IDART:Mapping}.  Furthermore, as this approach truly measures cantilever displacement, it is much less susceptible to electrostatics than traditional OBD detection, which measures a change in cantilever angle from which it extrapolates the cantilever displacement. Consequently, this approach serves to address the aforementioned hurdles to performing reliable PFM imaging on ferroelectric hafnia, recently allowing the observation of domains in polycrystalline ferroelectric hafnia films \cite{Bemis2026IDART:Mapping}.

Among the five polar polymorphs of hafnia \cite{Huan2014PathwaysHafnia, NicolaieCernov2026FamilyEffects}, there are two ferroelectric phases of hafnia that have been experimentally obtained in the form of epitaxial thin films. These are i) the $Pca2_1$ (OIII) phase seen in the first report of ferroelectricity in polycrystalline hafnia \cite{Boscke2011FerroelectricityFilms}, which can be grown epitaxially on yttria-stabilized zirconia (YSZ) substrates \cite{Shimizu2015GrowthFilm}, and ii) the rhombohedral $R3m$ (R) phase subsequently reported for epitaxial films of hafnia grown on La$_{0.7}$Sr$_{0.3}$MnO$_3$-buffered SrTiO$_3$ (STO) \cite{Wei2018AFilms}. In this work, we employ interferometric PFM in the form of both single-frequency (iSF) and dual-frequency (iDART) modes to present images of pristine ferroelectric domains in epitaxial films of OIII and R-phase hafnia grown by pulsed laser deposition (PLD) on YSZ(100), YSZ(111) and STO(100) substrates.

    \subsection*{Imaging in-plane stripe domains in OIII-phase hafnia}

\begin{figure*}[!ht]
    \centering
    \includegraphics[width=\linewidth]{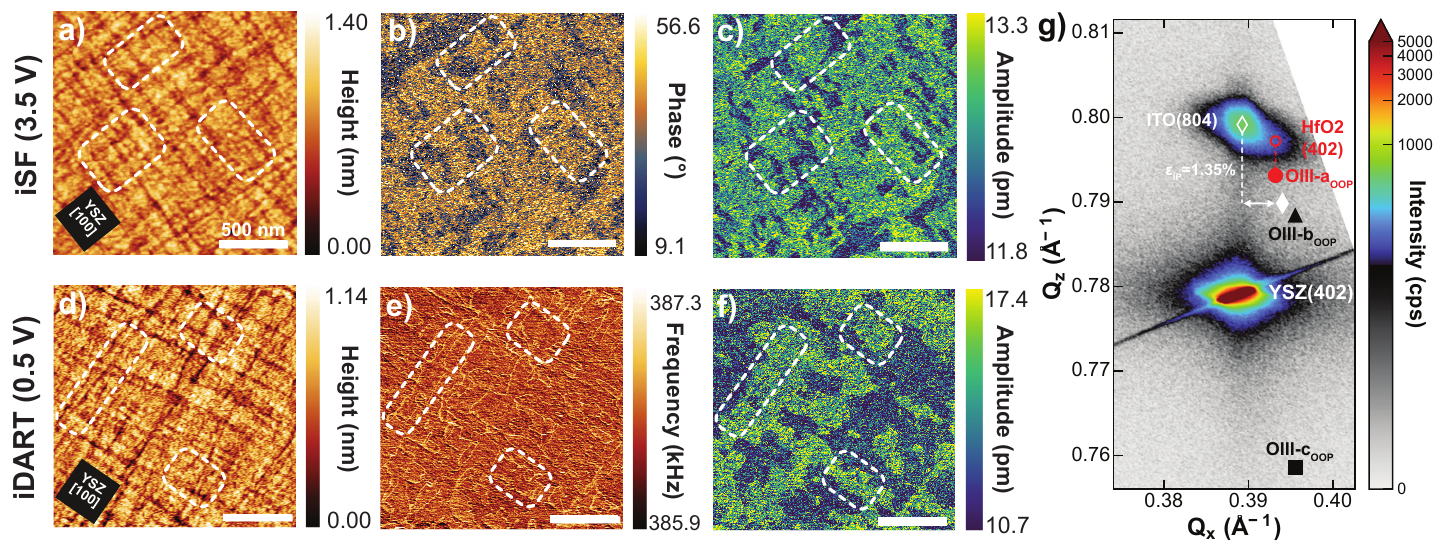}
    \caption{a) Topography, b) phase and c) amplitude mapping for a 5 nm HfO$_2$ film grown on ITO-buffered YSZ(100), as obtained from single-frequency vector PFM measurements with a QPDI detector (iSF) performed with an AC drive of 3.5 V. d) Topography, e) frequency and f) amplitude mapping from iDART PFM measurements performed on the same sample with an AC drive of 0.5 V. Insets in both topography measurements highlight the YSZ(100) substrate orientation relative to the scan, while dashed outlines are used to highlight certain features. g) RSM around the YSZ(402) reflection with overlaid bulk positions for differently-oriented OIII-phase variants and ITO.}
    \label{fig:YSZ100}
\end{figure*}
    
We begin by examining a 5 nm epitaxial film of OIII-phase HfO$_2$ grown on ITO-buffered YSZ(100) through both iSF (Fig. \ref{fig:YSZ100}a-c) and iDART (Fig. \ref{fig:YSZ100}d-f) measurements performed on an Oxford Asylum Vero AFM equipped with a QPDI analyzer. The amplitude and phase images of the iSF measurements with a drive amplitude of 3.5 V reveal a stripe-like domain configuration with the domain walls oriented along the two in-plane axes of the YSZ (100) substrate. Although the topography presents striped features along the substrate axes, we can verify that the observed domain configuration is not the result of crosstalk. Since the voltage necessary to image domains in iSF is large enough to induce electrostatic/electrochemical artifacts, we perform subsequent iDART measurements at 0.5 V and verify that the features are reproduced and are, therefore, intrinsic in nature. An intrinsic $d_{eff}$ of $\sim$ 4.2 pm/V can then be extrapolated for OIII-phase HfO$_2$ films, which falls in line with literature values \cite{Dutta2021PiezoelectricityHafnia, Buragohain2022QuantificationMicroscopy, Cheng2024TunableStrain, Lu2024ElectricallyHf0.5Zr0.5O2}. Notably, DART measurements performed using a standard OBD-based microscope (Fig. S\ref{fig:VeroVSCypher}) show no meaningful features, highlighting the need of the lower noise floor provided by interferometric detection to investigate the domain structure of hafnia-based ferroelectrics.

Deconvolution of vertical and lateral components based on vector PFM iSF measurements (Fig. S\ref{fig:Deconvolution}) reveals that the observed domains possess purely in-plane polarizations \cite{Dragland2026InterferometricPolycrystals}. This accounts for the much stronger amplitude contrast relative to the phase contrast obtained in PFM and matches observations based on x-ray diffraction (XRD). Indeed, Fig. \ref{fig:YSZ100}g shows a reciprocal space map (RSM) around the YSZ(402) reflection, where it can be deduced that the OIII-phase HfO$_2$ film is [100]-oriented and not strained to the substrate. Consequently, the observed in-plane domains correspond to 90° rotations of the polar \(b\) axis around the (out-of-plane) \(a\) axis such that it is parallel to the in-plane axes of the YSZ(100) substrate. Notably, this means that the significantly longer OIII-phase \(c\) axis (\(a\)=5.04 Å, \(b\)=5.07 Å, \(c\)=5.27 Å) of the HfO$_2$ film is also in-plane and, therefore, that the present domain walls have a significant ferroelastic component. This is, in turn, consistent with the hardening that is observed at the domain walls in the frequency map obtained from iDART (Fig. \ref{fig:YSZ100}e) and may also account for the observed topography, where the resulting boundary lines help alleviate in-plane strain. 

\subsection*{Comparison of domain formation in [111]-oriented OIII-phase and R-phase hafnia}

\begin{figure*}[!ht]
    \centering
    \includegraphics[width=\linewidth]{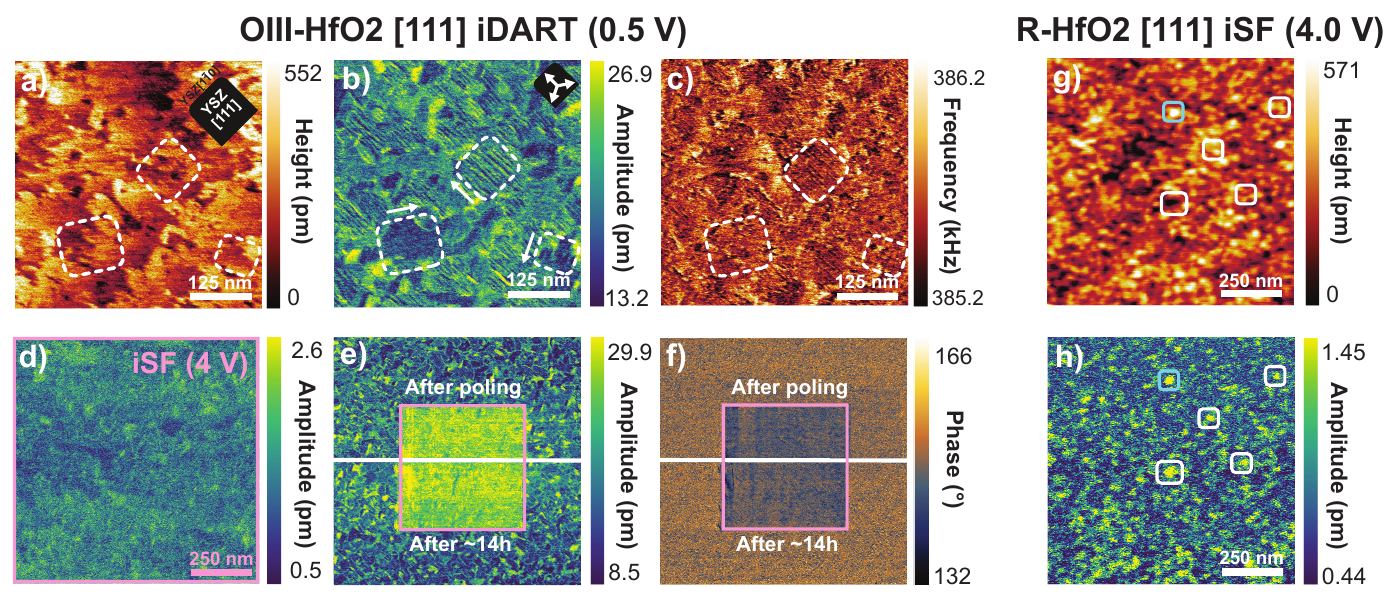}
    \caption{a) Topography, b) amplitude and c) frequency mapping from iDART PFM measurements performed with an AC drive of 0.5 V on a 5 nm HfO$_2$ film grown directly on YSZ(111). White boxes overlaid each of these maps highlight areas of different stripe domain orientations, which relate to one another by approximately 120°. d) Amplitude mapping from an iSF measurement with an AC drive of 4 V, which resulted in the poling of the structure shown in e) amplitude and f) phase maps from iDART measurements. g) Topography and h) amplitude of a 5 nm Y:HfO$_2$ film, as measured by iSF with an AC drive of 4 V.}
    \label{fig:YSZ111}
\end{figure*}

Before evaluating the PFM imaging for [111]-oriented OIII-phase and R-phase hafnia, an important distinction should be made. While the polar axis of [111]-oriented OIII-phase hafnia is only partially out-of-plane, it should be fully out-of-plane for R-phase hafnia. It is for this reason that, as we evaluate iDART PFM imaging of a 5 nm [111]-oriented OIII-phase HfO$_2$ film (Fig. \ref{fig:YSZ111}a-c), it is unsurprising that we find many domains of different polarization direction and magnitude. What is, however, striking is that the majority of observed domains take the form of thin stripe domains of an average $\sim$15 nm width, \emph{i.e.} only $\sim$17 unit cells wide. While a martensitic phase transition between the tetragonal and monoclinic phase in bulk HfO$_2$ is well studied \cite{Wolten1963DiffusionlessHafnia}, the presence of such lamellar domains in the present films may imply that the transition to the OIII-phase in HfO$_2$ is of a similar nature \cite{Noheda2023LessonsFerroelectrics}. The prospect of such a martensitic phase transition implies the presence of an an adaptive phase that enables elastic matching at the phase transition \cite{Khachaturyan1991AdaptiveTransformation}. This is further evidenced by existing temperature-dependent XRD measurements following the transition from cubic to OIII-phase in epitaxial Y:HfO$_2$ films grown on YSZ(110), which show very broad temperature ranges (on the order of 200°C) and no clear regime in which the expected intermediate tetragonal phase is singularly observed \cite{Shimizu2016TheFilm, Gonzalez2026DisentanglingHafnia}.

Closer examination of the domains present in these films reveal three distinct pairs of stripes parallel to the substrate $[1\overline{1}0]$, $[01\overline{1}]$ and $[\overline{1}10]$ directions (Fig. \ref{fig:YSZ111}b). As a result, it can be concluded that there are 6 polar OIII-phase domains present in the form of three pairs of domains related to one another by 120° in-plane rotations, where each striped pair represent matching [111]-oriented variants with the polar (\(b\)) axis more or less out-of-plane to provide the observed striped contrast. This exact domain configuration is corroborated by recently published work based on synchrotron XRD measurements of large volumes of reciprocal space that were performed on a comparable epitaxial 10 nm Hf$_{0.25}$Zr$_{0.75}$O$_2$ film grown on YSZ(111) \cite{Gonzalez2026DisentanglingHafnia}.

Unfortunately, we are unable to perform vector PFM iSF measurements to deconvolute the vertical and lateral response of each domain as we find that, due to the higher applied bias necessary to perform such measurements, we accidentally pole the sample in the process, as shown in Fig. \ref{fig:YSZ111}d-f. This poling is akin to the wake-up observed in epitaxial Hf$_{0.25}$Zr$_{0.75}$O$_2$ films grown on ITO-buffered YSZ(111) \cite{Gonzalez2026DisentanglingHafnia}, where, under an applied field, [111]-oriented domains can permanently reorient to maximize the polar axis component that is parallel to the applied field. Re-orientation of the domains under bias is likely facilitated by the mechanical softening that is observed at the ferroelastic domain walls (Fig. \ref{fig:YSZ111}c) in addition to their apparent low formation energy. Further, this effect is not necessarily exclusive to the present [111]-oriented epitaxial films, and may plausibly account for part of the wake-up effect that is commonly reported for polycrystalline films of ferroelectric hafnia \cite{Zhou2013Wake-upFilms, Schenk2015ComplexOxide}.

From a methodology standpoint, obtaining meaningful measurements from [111]-oriented OIII-phase hafnia further serve to highlight the power of iDART in the characterization of such materials. Firstly, in this orientation the lateral and vertical piezoelectric response of hafnia becomes even weaker than the already weak response from [100]-oriented OIII-phase, making the requirement for a low noise floor even more stringent. Secondly, the domain configuration is modified upon application of an excessive bias, meaning a dual-excitation resonance tracking approach is necessary to make sure the measurement is free of artifacts and represents the pristine sample. Lastly, the size of the observed stripe domains requires an exceedingly high resolution, which is influenced by the above factors in addition to the choice of tip used.

For comparison of the characteristics of both ferroelectric hafnia phases, we perform iSF measurements at 4 V on a 5 nm [111]-oriented R-phase Y:HfO$_2$ (Y$_{0.07}$Hf$_{0.93}$O$_2$) grown epitaxially on LSMO-buffered STO(100) (Fig. \ref{fig:YSZ111}g-h). For this film, we observe no poling and a much weaker piezoelectric response that appears to reach the limit of the sensitivity of interferometric PFM. This response consists of small (presumably fully out-of-plane) circular domains averaging $\sim$40 nm in diameter which, resemble existing PFM characterization on comparable epitaxial films of hafnia \cite{Tan2023VectorFilms,Bemis2026IDART:Mapping}, as well as the circular topographical features that are a result of the columnar grain growth characteristic for this type of films \cite{Wei2018AFilms}. However, even though some features (e.g. blue box in Fig. \ref{fig:YSZ111}g-h) do appear to be coincident with the topography, various domains can be identified for which there is no matching topographical feature (white boxes in Fig. \ref{fig:YSZ111}g-h). Nonetheless, the present PFM characterization of R-phase HfO$_2$ remains fruitful since we can i) once again verify the structural and functional difference between the two ferroelectric phases of hafnia \cite{Gonzalez2026DisentanglingHafnia}, and ii) we can imply that the R-phase (which should have a fully out-of-plane polar axis) has a significantly lower $d_{eff}$ than the already small $d_{eff}$ of the OIII-phase.

\subsection*{Conclusions}
In this work, we highlight the power of interferometric PFM and, in particular iDART, to characterize the response of very thin (5 nm) and weakly piezoelectric thin films, using epitaxial films of the artifact-prone ferroelectric hafnia as an example. 

For HfO$_2$ grown on ITO-buffered YSZ(100) we report a purely in-plane polarization matching the [100] out-of-plane orientation expected from XRD. This in-plane polarization is arranged in domains delimited by 90° and 180° domain walls and follow the orientation of the in-plane axes of the YSZ(100) substrate. Due to the significant difference of the in-plane \(b\) (polar) and \(c\) OIII-phase axes, a significant strain is imposed at ferroelastic 90° domain walls, which is reflected in a hardening of the domain walls and a topography consisting of a series of striped grain boundaries.

Contrastingly, we observe a much more complex domain distribution for HfO$_2$ films grown on YSZ(111), where we can identify 3 pairs of extremely thin (13 nm, or 43 u.c.) [111]-oriented OIII-phase stripe domains that are reminiscent of martensitic twins and point to the presence of a martensitic phase transition\cite{Noheda2023LessonsFerroelectrics}. Through comparison of PFM measurements performed on the [111]-oriented OIII-phase and R-phase of hafnia, we are able to verify the structural discrepancies between the two, as R-phase hafnia exhibits a much weaker piezoresponse (despite having its polar axis fully out-of-plane) with only small circular domains present. We further find that measurements on [111]-oriented OIII-phase films may only be performed using iDART as they require high sensitivity and resolution (to resolve thin stripes of weak responses) and low applied bias. At larger biases the domains re-orient to maximize the polar component parallel to the applied field in a manner akin to the wake-up effects commonly reported in ferroelectric hafnia. This behavior is likely facilitated by the ferroelastic domain walls present in these lamella, which show a softening in iDART frequency maps.

This work provides a first glance at the various forms of pristine domain configurations may present themselves in hafnia-based ferroelectrics using interferometric PFM. That many of the present observations can be used to explain previous accounts of structural and electrical characterization demonstrates the value in adding this piece to the hafnia puzzle. However, this is merely a first step and ferroelectric hafnia still has to catch up with the many decades of PFM characterization other figurehead ferroelectrics have enjoyed. For this reason, it should be most exciting to the ferroelectric hafnia community that observing the variation of domain structures in hafnia under different strain, orientation, composition or environment conditions has finally been unlocked.

\subsection*{Experimental Methods}
\subsubsection*{Thin-film growth}
Epitaxial films of HfO$_2$ are synthesized by pulsed laser deposition (PLD) on single crystal substrates of SrTiO$_3$ and various orientations of yttria-stabilized zirconia (YSZ, 9.5 mol\% Y$_2$O$_3$) using a 248 nm excimer laser for ablation. Both LSMO and ITO targets were purchased from PI-KEM, while the HfO$_2$ target was synthesized by a solid-state reaction at 1400°C using HfO$_2$ (99\% purity) powders. LSMO layers of 30 nm are deposited at 775°C on STO(100) substrates using a laser fluence of 1.8 J/cm$^2$ and 1 Hz laser frequency under a 0.15 mbar oxygen atmosphere. ITO layers of 25 nm are deposited on YSZ substrates heated to 775°C under a 0.05 mbar oxygen atmosphere by interval deposition, consisting of 50 pulse bursts at a laser fluence of 1.4 J/cm$^2$ and 20 Hz frequency with 1.5 min intervals. Epitaxial hafnia layers are deposited at a substrate temperature of 800°C, laser fluence of 2 J/cm$^2$ and 2 Hz frequency under a 0.05 mbar oxygen atmosphere. After deposition, all samples were cooled to room temperature at a rate of 5°C/min in an oxygen pressure of 300 mbar.

\subsubsection*{Atomic force microscopy}
Interferometric PFM measurements were conducted on an Oxford Asylum Vero microscope equipped with a quadrature phase analyzer using Adama diamond tips (2.8 N/m) and $\sim$350 nN of tip-sample force. Vector PFM and its subsequent deconvolution into vertical and lateral components was performed by collecting a series of single-frequency excitation (iSF) measurements with the laser beam focused on different parts of the cantilever to increase sensitivity to certain modes of cantilever distortion, as schematically shown in Fig. \ref{fig:INTRO}b.

Supplementary optical beam deflection-based PFM measurements were conducted on an Oxford Asylum Cypher ES microscope using Budget Sensors Multi75E-G tips (3 N/m) and $\sim$500 nN of tip-sample force. All PFM measurements (whether OBD-based or interferometric) presented in this work were performed under ambient conditions.

\subsubsection*{X-ray diffraction}
Specular \(\theta/2\theta\) measurements were performed using a Cu K\(\alpha\) lab source (\(\lambda\) = 1.54 Å) on a Panalytical X'Pert Pro diffractometer in line focus. Reciprocal space maps were performed on a Cu K\(\alpha\) lab source (\(\lambda\) = 1.54 Å) using a Bruker D8 Discover diffractometer equipped with a Dectris Eiger 300K 2D detector.

\subsection*{Data Availability}

Data supporting this study is available in DataverseNL at INSERTLINKHERE.

\subsection*{Author Contributions}

The project was conceived and coordinated jointly by J.vGG., M.F.S and B.N, while project supervision was done by B.N. and R.P. Epitaxial thin film synthesis and subsequent x-ray diffraction measurements were performed by J.vGG. Interferometric piezoresponse force microscopy was performed by M.F.S with support from G.S. and R.P., while supplementary OBD-based piezoresponse force microscopy was done by J.vGG. Deconvolution of the in-plane and out-of-plane components of iSF vector PFM measurements was performed by R.P. All authors participated in the analysis, discussion and interpretation of the results. J.vGG. wrote the manuscript together with M.F.S and B.N., with input from all authors. 

\subsection*{References}
\singlespacing
\renewcommand*{\bibfont}{\small}
\printbibliography[heading=none]

\subsection*{Acknowledgments}
The authors thank Jacob Baas and Joost Zoestbergen for technical support. This publication is part of the TRICOLOR project, which is financed by the Dutch Research Council (NWO) through grant OCENW.M20.005 and by the Luxembourg National Research Fund (FNR) through grant INTER/NOW/20/15079143/TRICOLOR. M.F.S.\ acknowledges funding from the HORIZON-MSCA-2024-PF RECOMPUTE (101203197). M.F.S.\ and B.N.\ acknowledge funding from the HORIZON-CL4-2023 grant CONCEPT (101135946).

\subsection*{Conflict of Interest}
The authors declare there are no conflicts of interest.
\end{multicols}

\pagebreak

\subsection*{Supplementary Information}

\setcounter{figure}{0}
\renewcommand{\figurename}{Fig. S}
\vspace*{-3mm}
\begin{figure}[ht]
    \centering
        \includegraphics[width=1\textwidth]{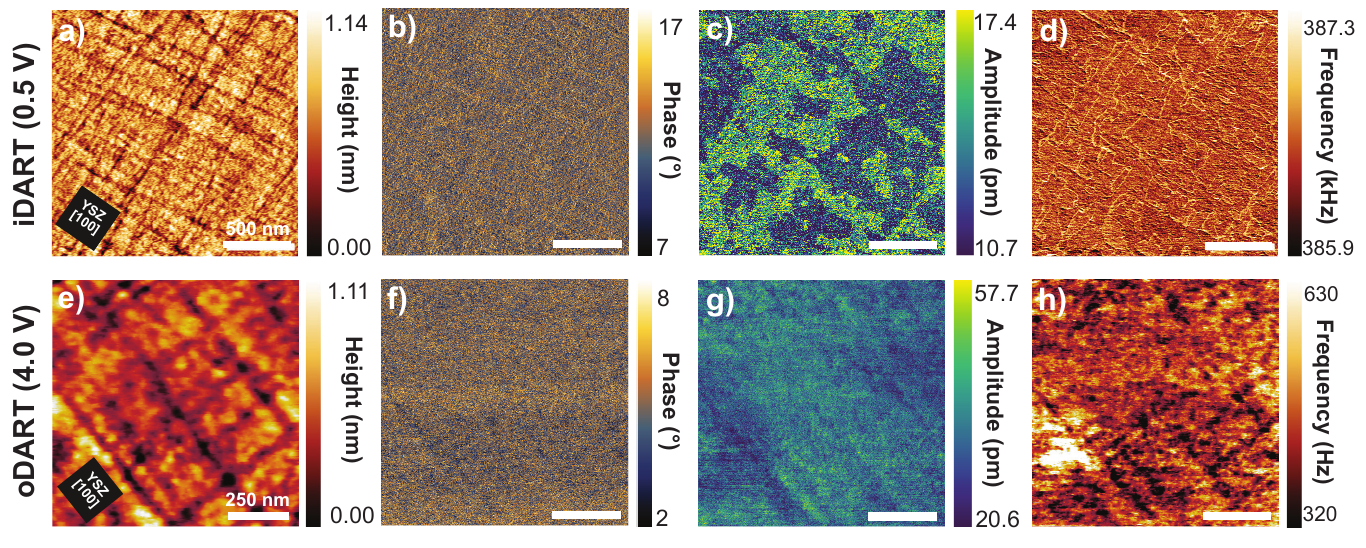}
        \hfill
    \caption{Comparison of measurements performed on the same 5 nm HfO$_2$ film grown on ITO-buffered YSZ(100) shown in Fig. \ref{fig:YSZ100} of the main text using iDART at 0.5V in the Oxford Asylum Vero and oDART at 4.0V in the Oxford Asylum Cypher.}
    \label{fig:VeroVSCypher}
\end{figure}

\begin{figure}[h!]
    \centering
        \includegraphics[width=0.9\textwidth]{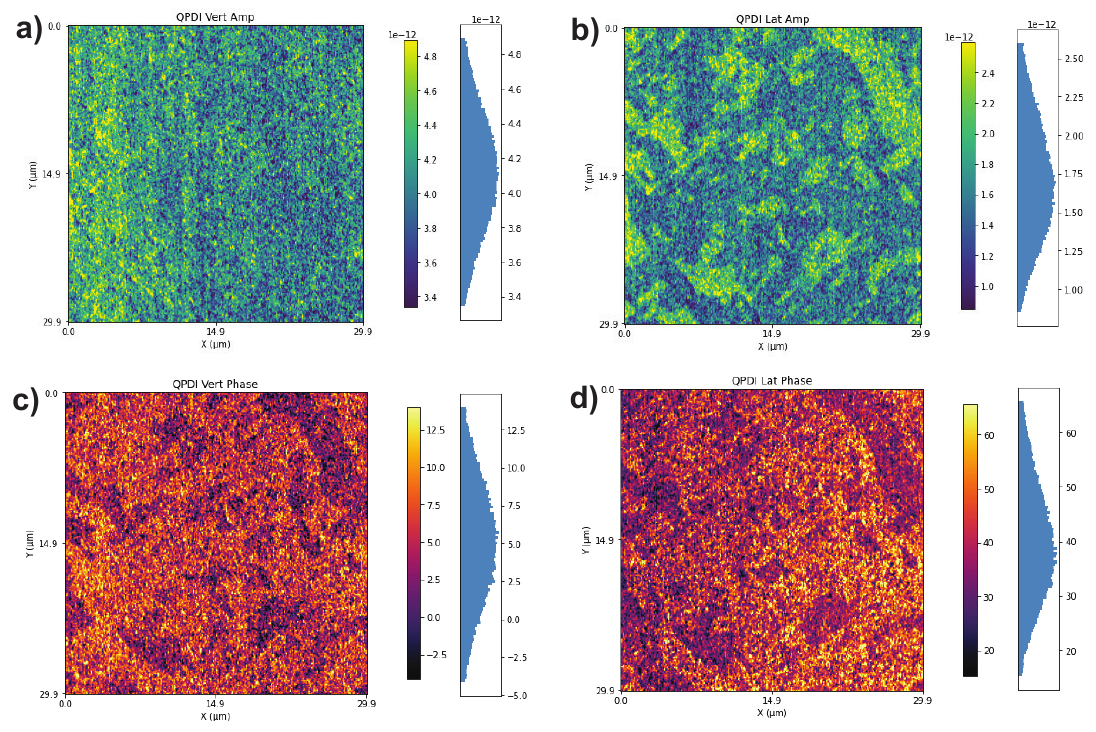}
        \hfill
    \caption{Deconvolution of the in-plane (lat.) and out-of-plane (vert.) components of the amplitude and phase measured for the same 5 nm HfO$_2$ film grown on ITO-buffered YSZ(100) shown in Fig. \ref{fig:YSZ100} of the main text with iSF vector PFM at 3.5V.}
    \label{fig:Deconvolution}
\end{figure}

\begin{figure}[h!]
    \centering
        \includegraphics[width=1\textwidth]{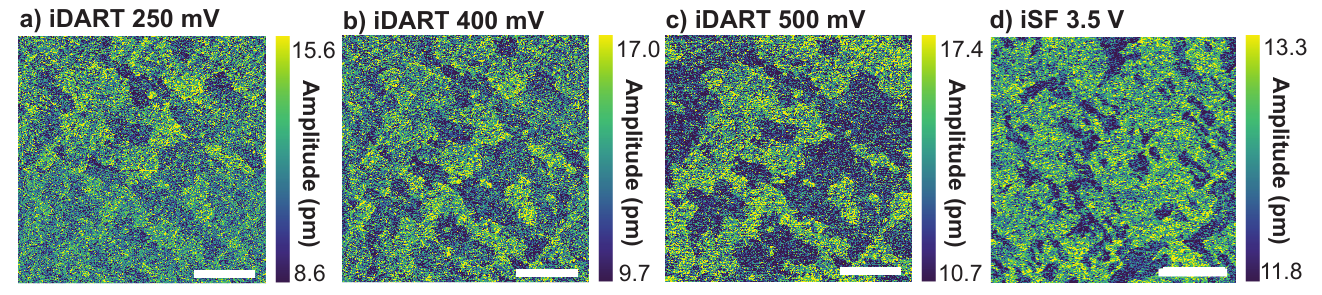}
        \hfill
    \caption{Amplitude mapping from a-c) iDART and d) iSF PFM measurements performed at different AC drive amplitudes on the 5 nm HfO$_2$ film grown ITO-buffered YSZ(100) shown in Fig. \ref{fig:YSZ100} of the main text.}
    \label{fig:OIII(100)Amplitudes}
\end{figure}

\begin{figure}[h!]
    \centering
        \includegraphics[width=1\textwidth]{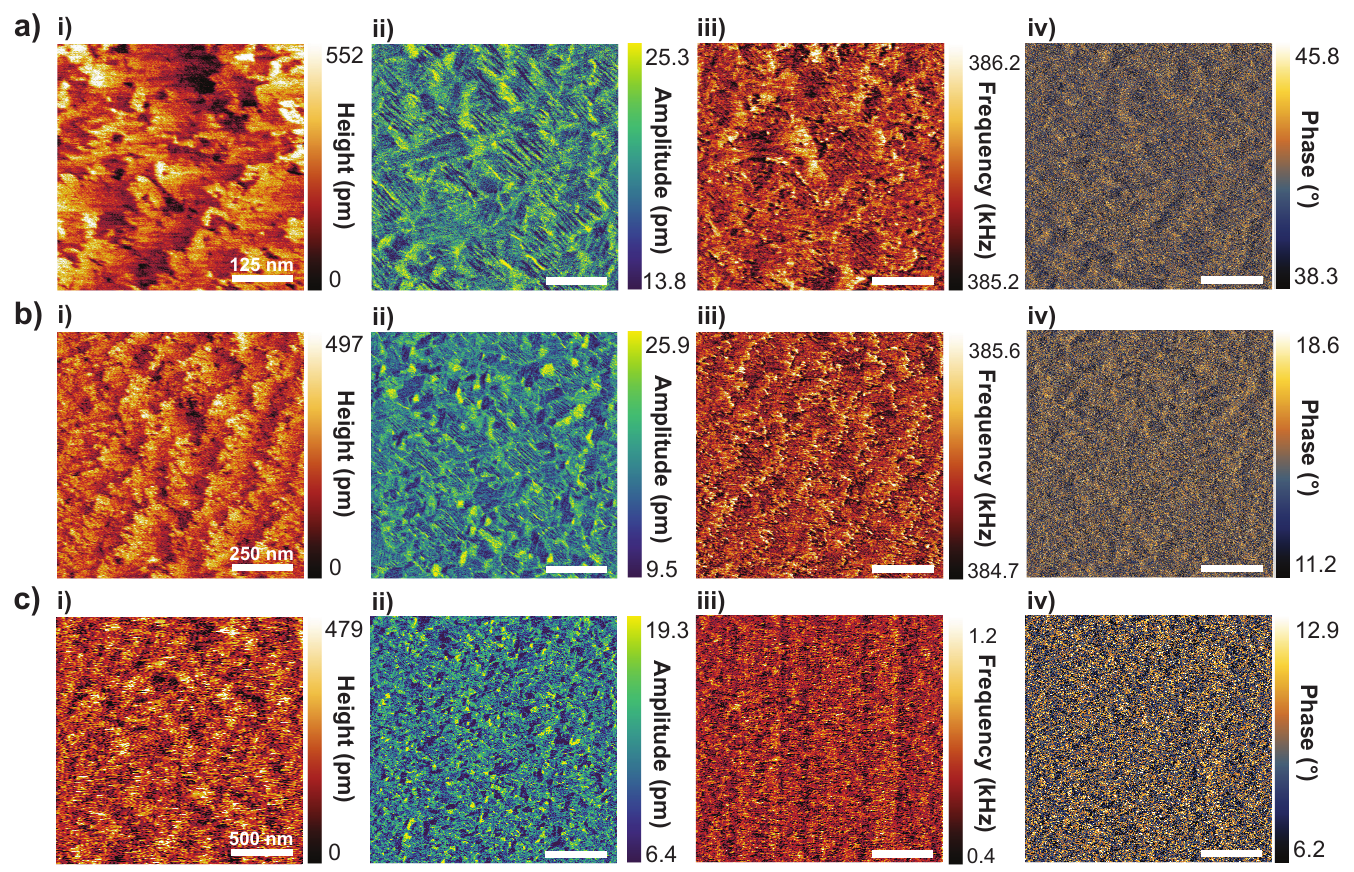}
        \hfill
    \caption{i) Topography, ii) amplitude, iii) frequency mapping and iv) phase from iDART PFM measurements performed at different magnifications with an AC drive of 0.5 V on the 5 nm HfO$_2$ film on YSZ(111) shown in Fig. \ref{fig:YSZ111} of the main text.}
    \label{fig:OIII(111)Sizes}
\end{figure}

\begin{figure}[h!]
    \centering
        \includegraphics[width=1\textwidth]{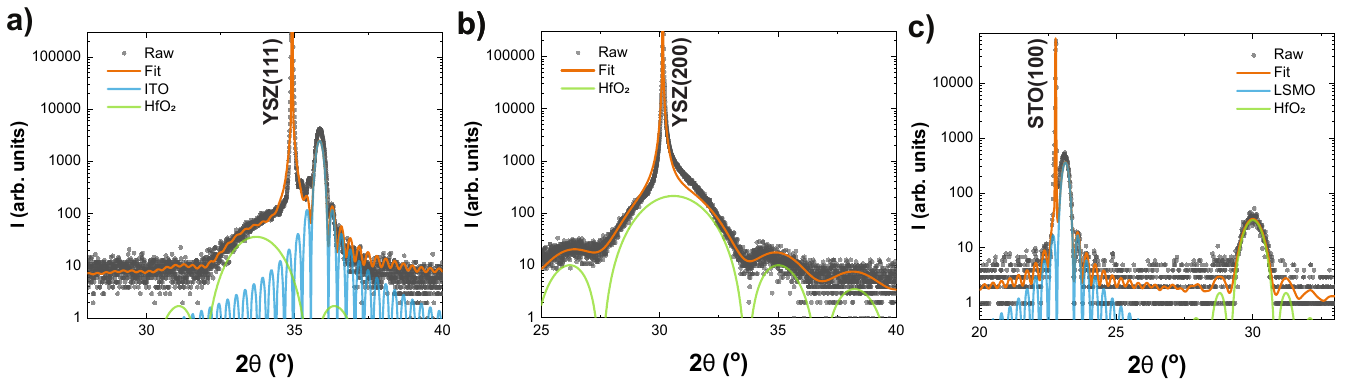}
        \hfill
    \caption{Specular \(\theta/2\theta\) XRD measurements for the samples presented in Figs. \ref{fig:YSZ100}-\ref{fig:YSZ111}. a) 5 nm OIII-phase HfO$_2$ film grown on ITO-buffered YSZ(100). b) 5 nm OIII-phase HfO$_2$ film grown on YSZ(111. c) 10 nm R-phase Y:HfO$_2$ grown on LSMO-buffered STO(100).}
    \label{fig:SpecularXRD}
\end{figure}

\end{document}